\documentclass[%
 amsmath,amssymb,
 aps,
 pra,
 floatfix,
]{revtex4-2}

\usepackage{graphicx}
\usepackage{dcolumn}
\usepackage{bm}
\usepackage{hyperref}
\usepackage{gensymb}

\newcommand{\En}{\mathcal{E}}

\newcommand{\Diff}{D}

\begin{document}

\title{From droplets to capsules: a dimensionless number \\ to characterize diffusion across particle-coated interfaces}

\author{M. Camagna}
\author{T.J.J.M van Overveld}%
\author{A.T. Oratis}
\author{V.Garbin}
 
\affiliation{%
 Department of Chemical Engineering, Delft University of Technology,
 van der Maasweg 9, Delft, 2629 HZ, The Netherlands
}%


\begin{abstract}
\noindent\textit{Hypothesis}\\ Diffusion in Pickering emulsions underpins applications ranging from encapsulation to chemical conversion. Existing diffusion models are either too detailed for the relevant time and length scales or too narrowly tailored to the applications for which they were developed. A unified diffusion model should be able to predict the performance in any scenario and apply to any particle property or morphology. \\ \textit{Model development}\\ In this work, a theoretical model for unsteady diffusion of a solute through the interface of a Pickering droplet is presented. The model describes the particle coating as a layer with a reduced diffusion coefficient. We solve the model equations numerically to systematically study the effect of coating and solvents' properties on interfacial diffusion. We also derive analytical solutions that are valid in the two limiting regimes where a Pickering drop behaves as a bare drop or as a capsule.\\  \textit{Findings}\\ Based on our analysis, we introduce a dimensionless parameter, the Encapsulation number, that rationalizes the two limiting regimes. In the bare drop regime, mass transfer of solute is governed by diffusion in the bulk fluid; in the capsule regime, it is governed by diffusion through the interfacial coating. This result captures literature data for a variety of systems and provides a practical criterion for the design of multiphase systems with coated droplets and bubbles, with the potential to accelerate innovation in sustainable chemical conversion, drug delivery, and food and cosmetic science.
\end{abstract}

\maketitle

\section{Introduction}\label{intro}
Pickering emulsions are exceptionally stable because solid particles adsorb strongly at the droplets' interface and prevent coalescence \cite{Aveyard2003Emulsions}.
Discovered more than a century ago \cite{Ramsden1904, Pickering1907}, particle-stabilized emulsions have found applications ranging from sustainable chemical conversion \cite{Crossley2010, Wu2011, Zhang2016} to the encapsulation of pharmaceutical \cite{simovic2007nanoparticle}, food \cite{schroder2019can}, and cosmetic \cite{binks2010selective} ingredients. Control of mass transfer across particle-laden interfaces crucially affects performance in both encapsulation and chemical conversion applications: controlled release at a prescribed rate is required for encapsulation; while for chemical conversion, the transport of reactants and products across the interface should not introduce an important mass transfer limitation. Because the particles reduce the area available for diffusion across the interface, understanding their effect is central to the design of Pickering emulsions in both applications.

In chemical conversion applications, any hindrance caused by the particles on the diffusion of reactants can slow down the reaction. Experimental studies show that the reaction rate is higher for an emulsified system than in the corresponding stirred bi-phasic system \cite{Wu2011}, even when the emulsion is not stirred \cite{Wei2016}, and that using a larger amount of particles, or making smaller particles, increases the reaction rate \cite{Wei2016, Li2020}. However, the observed variations in the reaction rate reflect both the influence of the particles on mass transport and their influence on the liquid-liquid contact area, making it difficult to distinguish between the two effects.

Encapsulation studies typically measure the macroscopic release of a solute by sampling over time the supernatant liquid \cite{simovic2007nanoparticle} or gas above the emulsion \cite{binks2010selective}, or by contacting the emulsion with a membrane \cite{frelichowska2009topical} or another liquid \cite{vandergheynst2010storage}. Two studies comparing the rate of release from a Pickering emulsions and from a surfactant-stabilized emulsion found contrasting results: one study didn't report a significant effect of the particles \cite{miyazaki2017drying}, while the other identified a hindrance of the particles, which was increased when compressing the particle layer \cite{binks2010selective}. Similar experiments on release from colloidosomes reported no significant effect of the particles on the depletion time, unless high surface coverage is achieved by swelling the particles \cite{Jia2023}, sintering the layer \cite{Yow2009}, coating the droplets with a polymer \cite{Thompson2010}, or buckling the layer \cite{Kim2007}.

\begin{figure*}[t]
    \centering
    \includegraphics[width=8cm]{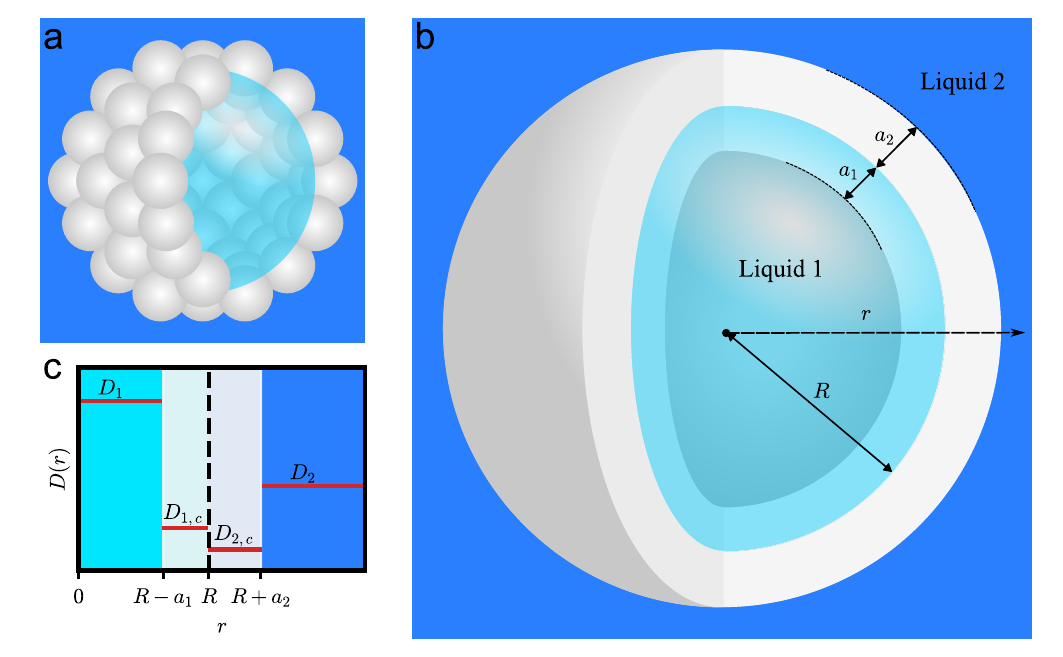}
    \caption{Coated droplet model: (a) a droplet can be coated with particles of various shapes and properties; (b) schematic representation of the proposed model, in which the coating is treated as a continuous medium characterized by an effective diffusivity; (c) corresponding effective diffusivity profile, detailed in Equation~\ref{eq:diffusion-effective-diff}.}
    \label{fig:model}
\end{figure*}

Quantitative measurements of concentration fields based on fluorescence imaging \cite{Rodriguez2017,Salmon2026}, have been applied to map the release of a fluorescent solute from single Pickering droplets coated by monolayers of fumed silica nanoparticles \cite{Liu2024} or monodisperse polystyrene microspheres \cite{Oratis2026}. These experiments did not reveal a significant effect of the particle coating on diffusion across the interface. These observations were rationalized using an unsteady diffusion model that accounts for the effect of a monolayer of spheres simply via the reduced interfacial area available for diffusion \cite{Overveld2025,Oratis2026}. This model revealed that particles can hinder diffusion on experimental timescales only for extremely high surface coverages \cite{Overveld2025}, and that the physico-chemical properties of the solvent-solvent-solute system dominate the diffusion timescales. 

The colloidal particles used in encapsulation and chemical conversion applications are often anisotropic, such as nanotubes \cite{yang2010aerobic, von2017halloysites}, crystals \cite{del2024crystal}, mica particles \cite{miyazaki2017drying}, and cells \cite{Chen2015}; can have inhomogeneous surface properties, such as Janus particles \cite{faria2010phase}; and can be porous, such as zeolites \cite{Zapata2012} and metal-organic frameworks \cite{shi2016enzyme}. Detailed modeling accounting for particle shape and surface properties has been performed using the Lattice–Boltzmann method \cite{gunther2013lattice}, dissipative particle dynamics \cite{zhao2016dynamics}, and molecular dynamics \cite{gao2016effects, de2016functionalized, fan2011amphiphilic}, which can, for instance, reveal the stabilizing mechanism of the particles. Because these methods are still too computationally intensive to be applicable at the time- and length-scales of macroscopic mass transfer, reduced-order models that effectively account for the effect of the interfacial layer of particles are useful tools to study diffusion in Pickering emulsions in view of controlling performance in applications. Such models have been developed, for instance, to fit experimental data from chemical reactions \cite{Jimare2013} and solute release from colloidosomes \cite{Yow2009}, or to represent simultaneous solute release and particle dissolution \cite{latorre2026precise}. Despite their usefulness in specific applications, these models are limited in their applicability because they do not model the concentration gradients driving diffusion in particle-coated droplets \cite{Liu2024}. A model that is applicable to any Pickering emulsion system and able to predict the entire range of behaviors, from good encapsulation to the absence of any hindrance to diffusion, is currently missing. Such a unified model will enable the rational design of Pickering emulsions for a variety of applications, and thereby facilitate the industrial adoption of these technologies.

We develop an unsteady diffusion model that treats the interfacial particle layer as a continuous, homogeneous coating, and describes its hindering effect through an effective diffusivity. First, we investigate the effects of the thickness and effective diffusivity of the coating on interfacial diffusion of a solute, assuming a fictitious solvent pair with identical properties inside and outside the droplet. The effective diffusion model recovers established results for monolayers of spheres described via a reduced interfacial area \cite{Overveld2025,Oratis2026}. We then consider the effects of the physico-chemical properties of the solvents, namely solute diffusivity and partition coefficient, and analyze how they influence diffusion across the coating. This generalized mathematical model for unsteady diffusion across an interfacial coating is applicable to a variety of systems, and can be used to model and control mass transfer in Pickering emulsions. 

\section{Governing equations}\label{equations}
We consider a three-component system: two immiscible solvents and a solute. The droplet is a sphere of radius $R$ made of liquid $1$ and surrounded by liquid $2$ (Figure~\ref{fig:model}). We define a spherical coordinate system with origin at the centre of the drop. Due to the spherical symmetry of the system, the problem only depends on the radial coordinate $r$.
We denote as $C$ the concentration of solute at position $r$ and time $t$. At the liquid-liquid interface, $C$ must satisfy local thermodynamic equilibrium,
\begin{equation}\label{eq:thermo-eqilibrium}
    C\big|_{r\to R^-} = \kappa C\big|_{r\to R^+} \quad \text{at }r=R,
\end{equation}
and continuity of fluxes,
\begin{equation}\label{eq:continuity-fluxes}
    \left(D\frac{\partial C}{\partial r}\right)_{r\to R^-} = \left(D\frac{\partial C}{\partial r}\right)_{r\to R^+} \quad \text{at }r=R,
\end{equation}
where the symbol $\Diff$ denotes the solute diffusivity, and $\kappa$ the partition coefficient of the solute between the two liquids. We assume that partitioning at the interface is unaffected by the coating, similar to \cite{Oratis2026}. This assumption is justified by the fact that the layer of particles at the interface does not affect the solubility of the solute in the two solvents. We also assume that the solution is dilute, such that $\kappa$ is constant and any diffusion of solute across the droplet interface does not affect $R$. 

We account for the effect of the coating, regardless of particle shape and morphology (Fig.~\ref{fig:model}a), as a reduction of the local diffusivity compared to the bulk fluid. As shown in Fig.~\ref{fig:model}b, we treat the coating as a continuous medium with a uniform effective diffusivity, which can be different in the two regions of the coating that are embedded in the two different solvents. Because the solute diffusivity is generally different in the two liquids, and different within the coating and outside, we define 4 domains and thus 4 values of $\Diff$. We assume $\Diff$ is uniform within each domain, such that $\Diff=\Diff(r)$.

The unsteady diffusion equation, 
\begin{equation}\label{eq:diffusion-effective-diff}
    \frac{\partial C(r,t)}{\partial t} = \Diff(r)\frac{1}{r^2}\frac{\partial}{\partial r}\left(r^2\frac{\partial C}{\partial r}\right),
\end{equation}
can then be solved in each domain, with
\begin{equation}\label{eq:diffusivity-profile-general}
    \Diff(r)=
    \begin{cases}
        \Diff_1, & \text{for } \qquad \quad 0<r<R-a_1,\\
        \Diff_{\mathrm{c},1} & \text{for }\ \ R-a_1<r<R,\\
        \Diff_{\mathrm{c},2} & \text{for }\qquad \ \ \ R<r<R+a_2,\\
        \Diff_2 & \text{for } \qquad \qquad \ \ \ r > R+a_2.
    \end{cases}
\end{equation}
For each liquid $i$, $\Diff_i$ is the diffusivity, $a_i$ is the coating thickness, and $\Diff_{\mathrm{c},i}$ is the diffusivity in the coating, as shown in \ref{fig:model}c.

For the simple case of monodisperse, spherical particles, we can compare the results of this effective diffusivity model with the results of a model describing the effect of particles on mass transfer as a reduction in the interfacial area available for diffusion \cite{Liu2024}. To do so, we extend the model previously applied to planar \cite{Overveld2025} and cylindrical \cite{Oratis2026} interfaces to the spherical geometry considered here. The reduction in area available for diffusion caused by the particles is described by the Fick-Jacobs equation,
\begin{equation}\label{eq:Fick-Jacobs}
    \frac{\partial C(r,t)}{\partial t} = \frac{1}{A(r)}\frac{\partial}{\partial r}\left[A(r)\Diff(r)\frac{\partial C(r,t)}{\partial r}\right],
\end{equation}
with $A(r)= 4\pi r^2\big[1-\phi(r)\big]$ the cross-sectional area available for diffusion at radial coordinate $r$. As in \cite{Oratis2026}, the surface coverage $\phi(r)$ is given by
\begin{equation}\label{eq:coverage-cartesian}
    \phi(r) = 
    \begin{cases}
       \phi_0\left[ 1 - \left(\dfrac{r-R}{a}\right)^2 \right] & \text{for }|r-R|\leq a,\\
       0, & \text{for }|r-R|> a.
    \end{cases},
\end{equation}
with $a$ the radius of the spherical particles. The effective diffusivity was shown to be a function of the surface coverage \cite{Overveld2025} and to change over time. Written in the present notation, the conversion is
\begin{equation}\label{eq:diff-coverage-conv}
    \Diff_{\mathrm{c},1} \approx
    \begin{cases}
        \Diff_1(1 - \phi_0)^2 & \text{for } \qquad \qquad t\Diff_1/a^2 < 1-\phi_0,\\
        \Diff_1\sqrt{1 - \phi_0} & \text{for }1-\phi_0 <t\Diff_1/a^2 < \dfrac{1}{1-\phi_0},\\
        \Diff_1 & \text{for }\qquad \qquad t\Diff_1/a^2 > \dfrac{1}{1-\phi_0}.
    \end{cases}
\end{equation}
The three time regimes were identified as the short-time limit where the coating dominates, an intermediate regime, and the long-time limit where the bulk dominates \cite{Overveld2025}. In the Supplementary Information, we show that, for the values of $a/R$ investigated in this work, neglecting the curvature (Eq.~\eqref{eq:coverage-cartesian}) introduces only a negligible error in the coverage (Fig.~S9).

\section{Solution approach}\label{approach}
To simplify the analysis, we assume that the interface falls in the middle of the coating ($a_1=a_2=a$), which corresponds to an intermediate wettability of the particles (contact angle $\theta = 90$\degree). This assumption is justified by the observation that solid particles must have an intermediate wettability to give a stable emulsion \cite{binks2002solid}.
In the Supplementary Material (Fig.~S7) we show that relaxing this assumption has no qualitative effect on the results.

As boundary conditions, we enforce zero flux far from the droplet, spherical symmetry in the center, and continuity of concentration and flux at the two fluid--coating interfaces, located at $r=R-a$ and $r=R+a$ respectively.
As initial condition, we assume the concentration inside the droplet at $t=0$ to be uniform at $C_{\mathrm{in}}$, and the concentration outside the droplet to be uniform at $C_{\mathrm{out}}$.
We introduce the following dimensionless variables:
\begin{subequations}\label{eq:non-dimensional-var}
     \begin{equation}\label{eq:non-dimensional-C}
       c = \frac{C^* - \kappa C_{\mathrm{out}}}{C_{\mathrm{in}} - \kappa C_{\mathrm{out}}}
     \end{equation}
     \begin{equation}
       \xi = \frac{r}{R},
     \end{equation}
     \begin{equation}
       \tau = \frac{t\Diff_1}{R^2},
     \end{equation}
 \end{subequations}
where $C^*$ is defined as
\begin{equation}
    C^* =
    \begin{cases}
        C, & \text{for }r<R,\\
        \kappa C, & \text{for }r>R,
    \end{cases}
\end{equation}
such that the concentration takes the same value on both sides of the interface and the initial condition is $c=1$ inside the droplet and $c=0$ outside.

The effective diffusivity model reduces the complexity of the problem at the expense of introducing 4 diffusion coefficients. To simplify the analysis, we can assume that the ratio between the diffusion coefficient in the coating and the one in the fluid is the same in both phases, that is, $\delta=\Diff_{c,1}/\Diff_1 = \Diff_{c,2}/\Diff_2$. This assumption holds when diffusion is primarily affected by the geometry of the coating. One can expect deviations in case of strong interactions of the solvent with the surface of the particles, especially if the interactions differ between the two phases.

The diffusivity in the four domains, made dimensionless with the diffusivity in the droplet ($\Diff_1$), is then given by
\begin{equation}\label{eq:diffusivity-general-nondim}
    \frac{\Diff(\xi)}{D_1} =
    \begin{cases}
        1, & \text{for } 0\leq \xi < 1-\alpha\ \\
        \delta, & \text{for }\ 1-\alpha < \xi < 1,\\
        \delta\Delta, & \text{for }1 < \xi < 1+\alpha\\
        \Delta, & \text{for } \xi > 1-\alpha,
    \end{cases}
\end{equation}
where we defined $\alpha=a/R$, the ratio between the thickness of the coating and the droplet radius, and $\Delta=\Diff_2/\Diff_1$, the ratio between the diffusivity of the solvent in liquid $2$ and liquid $1$.

The boundary conditions at the interface, Eq.~\eqref{eq:thermo-eqilibrium} and Eq.~\eqref{eq:continuity-fluxes}, become
\begin{equation}
    c\big|_{\xi\to1^-} = c\big|_{\xi\to1^+}
\end{equation}
and
\begin{equation}
    \left(\frac{\partial c}{\partial \xi}\right)_{\xi\to1^-} = \frac{\Delta}{\kappa} \left(\frac{\partial c}{\partial \xi}\right)_{\xi\to1^+}.
\end{equation}
Note that both $\alpha$, the coating-to-droplet size ratio, and $\delta$, the coating-to-liquid diffusivity ratio, characterize the coating. In contrast, $\Delta$, the diffusivity ratio, and $\kappa$, the partition coefficient, are determined by the properties of the two solvents.

To isolate the effect of the coating, we first assume $\Delta = 1$ and $\kappa = 1$, and solve numerically the effective diffusivity model, Eq.~\eqref{eq:diffusion-effective-diff}, and the coverage model for a layer of spheres, Eq.~\eqref{eq:Fick-Jacobs}. To compare the results of the two models, we use Eq.~\eqref{eq:diff-coverage-conv} to convert the interfacial coverage, $\phi_0$, to an effective diffusivity, $\delta$. The conversion is time-dependent; however, the initial regime is too short to affect diffusion, while in the long-time regime the coating diffusivity becomes equal to that of the surrounding fluid. We therefore use the intermediate-time regime, namely $\delta=\sqrt{1-\phi_0}$. Then, we analyze the effect of the fluid properties by keeping $\alpha$ and $\delta$ fixed and solving Eq.~\eqref{eq:diffusion-effective-diff} for $\kappa$ and $\Delta$ ranging from $10^{-3}$--$10^{3}$. This range well covers experimental values of the oil/water partition coefficient \cite{dunn1987role} and of diffusion coefficients in liquids, which typically go from $10^{-9}$ to $10^{-11}$ m$^2$/s \cite{perry1984handbook}. All numerical solutions are found using a Crank-Nicholson finite-difference solver implemented in Python \cite{DataAndCode}. We validated the numerical method by comparing it with the analytical solution for a bare droplet \cite{crank1975mathematics}. We also used order-of-magnitude analysis to derive simplified forms of the diffusion problem, valid for limit values of the equations' parameters. In the Supplementary Information we report the derivation and the analytical solution of these limiting regimes.

\section{Results and Discussion}\label{results}

\subsection{Effect of coating properties}

\begin{figure*}[t]
    \centering
    \includegraphics[width=14cm]{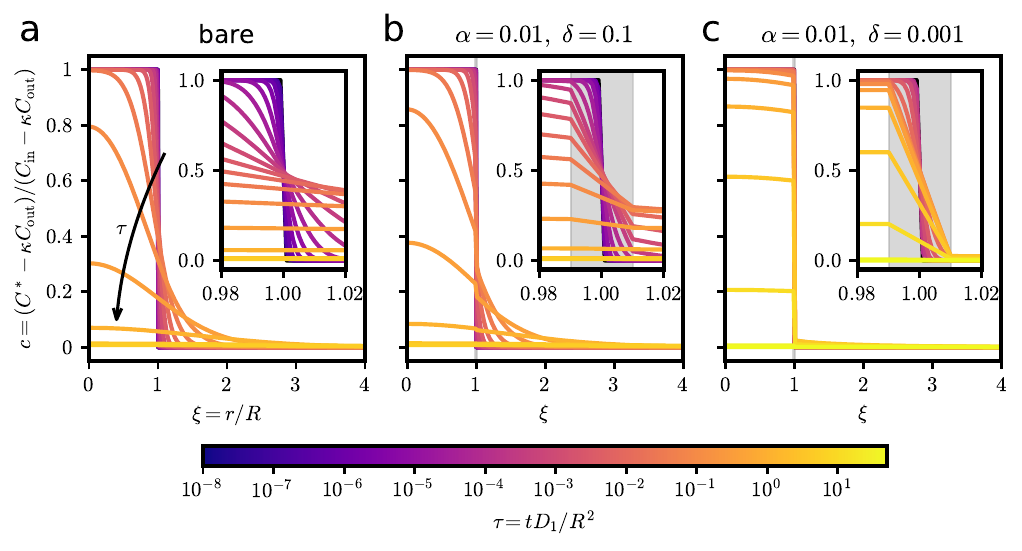}
    \caption{Effect of the coating-to-droplet diffusivity ratio, $\delta = \Diff_\mathrm{c,1}/\Diff_1$, for coating-to-droplet size ratio, $\alpha = a/R=0.01$, outer-to-inner-liquid diffusivity ratio $\Delta=\Diff_1/\Diff_2=1$ and partition coefficient $\kappa=1$: (a) concentration profile in a bare droplet over time; (b) concentration profile in a coated droplet with $\alpha = 0.01$ and $\delta = 0.1$, which resembles that of the bare droplet; (c) concentration profile in a coated droplet with $\alpha = 0.01$ and $\delta = 0.001$, which evolves on a timescale $10$ times longer and exhibits a steep gradient in the coating. Each plot includes an inset showing a close‑up of the droplet interface. The region occupied by the coating is shaded in gray.}
    \label{fig:conc-profiles}
\end{figure*}

The time evolution of the concentration profiles for droplets with different coating properties is compared in Fig.~\ref{fig:conc-profiles}.
The outer-to-inner-liquid diffusivity ratio and the partition coefficient are set to $\Delta = \Diff_2/\Diff_1 = 1$ and $\kappa=1$ to isolate the effect of the coating.
As a reference case, Fig.~\ref{fig:conc-profiles}a shows the concentration profiles of a bare droplet: for small dimensionless times, $\tau=t\Diff_1/R^2 \ll 1$, the concentration profile changes only slightly (darker lines), while for $\tau\approx 1$ (lighter lines) it rapidly changes to reach steady-state, with equal concentrations inside and outside the droplet (as $\kappa=1$).
Therefore, $\tau=1$ (in dimensional form, $t=R^2/\Diff_1$) corresponds to the time required for the concentration to equilibrate from $C_{\mathrm{in}}$ to $\kappa C_{\mathrm{out}}$ over a distance $R$. Therefore, it is the characteristic timescale of mass transfer between the droplet and the surrounding fluid.

We examine the effect of the coating by comparing a case with low hindrance to diffusion, with $\delta = 0.1$ (Fig.~\ref{fig:conc-profiles}b), to a case with high hindrance, with $\delta = 0.001$ (Fig.~\ref{fig:conc-profiles}c). The thickness of the coating is $\alpha=0.01$ for both cases. These parameters were selected to clearly show the qualitative difference between the two limiting cases. 
The droplet with lower hindrance of the coating (Fig.~\ref{fig:conc-profiles}b) undergoes a rapid concentration change at $\tau\approx1$, the same mass transfer timescale as for a bare droplet (Fig.~\ref{fig:conc-profiles}a). In contrast, the droplet with higher indrance (Fig.~\ref{fig:conc-profiles}c)  undergoes a significant concentration change only at $\tau\approx10$, one order of magnitude slower than for a bare droplet. The shape of the concentration profile is also different between the two cases: while in Fig.~\ref{fig:conc-profiles}b the jump in concentration across the layer is moderate, in Fig.~\ref{fig:conc-profiles}c a steep concentration gradient develops in the coating, with an almost uniform profile in the liquids. These observations indicate the presence of two distinct mass transfer regimes in a coated droplet, arising from the interplay of the coating properties, $\delta$ and $\alpha$.

\begin{figure*}
    \centering
    \includegraphics[width=15cm]{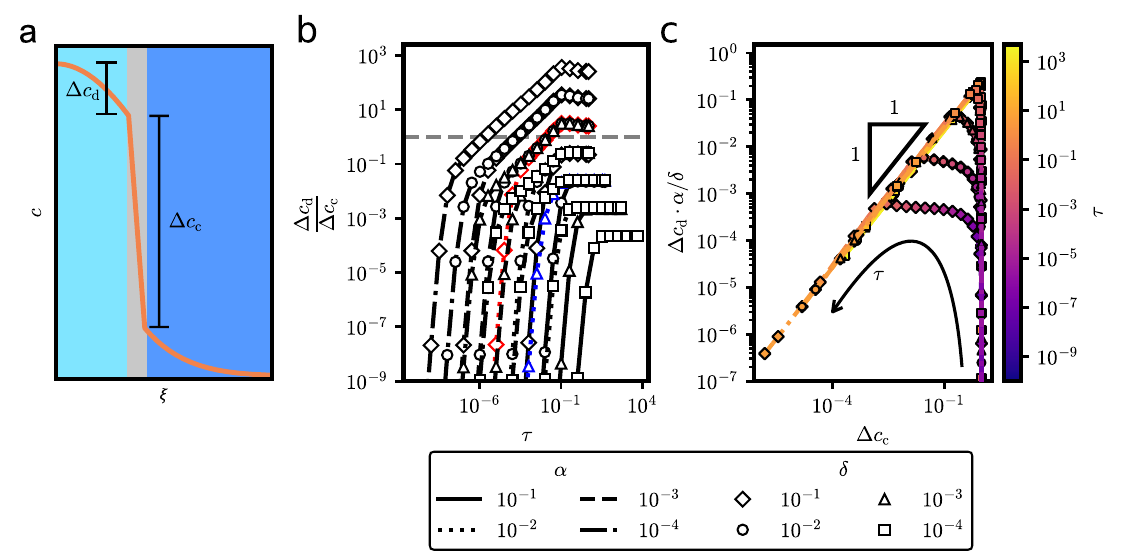}
    \caption{Concentration difference across the coating and in the droplet for all combinations of coating-to-droplet size ratio, $\alpha$, and coating-to-droplet diffusivity ratio, $\delta$, each taking values in $\{10^{-1}$, $10^{-2}$, $10^{-3}$, $10^{-4}\}$: (a) schematics of the concentration difference across the coating, $\Delta c_\mathrm{c} = c(1-\alpha) - c(1+\alpha)$, and in the droplet, $\Delta c_\mathrm{d} = c(0) - c(1-\alpha)$; (b) evolution over time of the ratio $\Delta c_\mathrm{d}/\Delta c_\mathrm{c}$, which becomes constant during droplet depletion and can be either larger or smaller than $1$. The red line corresponds to the droplet in Fig.~\ref{fig:conc-profiles}b and the blue line to the one in Fig.~\ref{fig:conc-profiles}c. (c) $\alpha/\delta$ times the concentration in the droplet versus the concentration difference across the coating, demonstrating their proportionality.}
    \label{fig:conc-diff}
\end{figure*}

Comparing the concentration gradients within the drop and within the coating, which in Fig.~\ref{fig:conc-profiles} were shown to be qualitatively different depending on the hindrance of the coating $\delta$, provides further insights into the two mass transfer regimes we identified. 
To analyze these gradients, we define the concentration difference across the coating, $\Delta c_\mathrm{c}=c(R-a)-c(R+a)$, and the concentration difference across the droplet, $\Delta c_\mathrm{d}=c(0)-c(R-a)$, as depicted in Fig.~\ref{fig:conc-diff}a. 

The time evolution of the ratio $\Delta c_\mathrm{d} / \Delta c_\mathrm{c}$ is shown in Fig.~\ref{fig:conc-diff}b for all the combinations of coating-to-droplet size ratio, $\alpha$, and coating-to-droplet diffusivity ratio, $\delta$, each taking values $\{10^{-1}$, $10^{-2}$, $10^{-3}$, $10^{-4}\}$. The ratio $\Delta c_\mathrm{d} / \Delta c_\mathrm{c}$ remains nearly constant throughout most of the diffusion process (note the logarithmic scale). 
A droplet with low hindrance of the coating (red curve in Fig.~\ref{fig:conc-diff}b; same case as in Fig.~\ref{fig:conc-profiles}b) exhibits a larger concentration difference across the droplet than across the coating, while a droplet with high hindrance (blue curve in Fig.~\ref{fig:conc-diff}b; same case as in Fig.~\ref{fig:conc-profiles}c) exhibits the opposite behavior. We can therefore distinguish two mass transfer regimes based on whether $\Delta c_\mathrm{d}/\Delta c_\mathrm{c}$ is larger or smaller than $1$.

Plotting the concentration difference across the droplet, $\Delta c_\mathrm{d}$, against the concentration difference across the coating, $\Delta c_\mathrm{c}$, reveals the collapse of all curves at long times when $\Delta c_\mathrm{d}$ is scaled with $\alpha / \delta$, as shown in Fig.~\ref{fig:conc-diff}c. At long times, for all values of $\alpha$ and $\delta$, $\Delta c_\mathrm{d}\cdot\alpha/\delta$ is proportional to $\Delta c_\mathrm{c}$.
From this analysis, one can see that the ratio $\alpha/\delta$ determines whether diffusion is dominated by the droplet ($\Delta c_\mathrm{c}<\Delta c_\mathrm{d}$) or by the coating ($\Delta c_\mathrm{c}>\Delta c_\mathrm{d}$). The first case, with $\alpha/\delta<1$, corresponds to Fig.~\ref{fig:conc-profiles}b, while $\alpha/\delta>1$ corresponds to Fig.~\ref{fig:conc-profiles}c. Because $\alpha/\delta$ delineates two distinct regimes of interfacial mass transfer, we introduce a new dimensionless group, 
\begin{equation}\label{eq:En-definition}
    \En = \frac{\alpha}{\delta}.
\end{equation}

\begin{figure*}
    \centering
    \includegraphics[width=12cm]{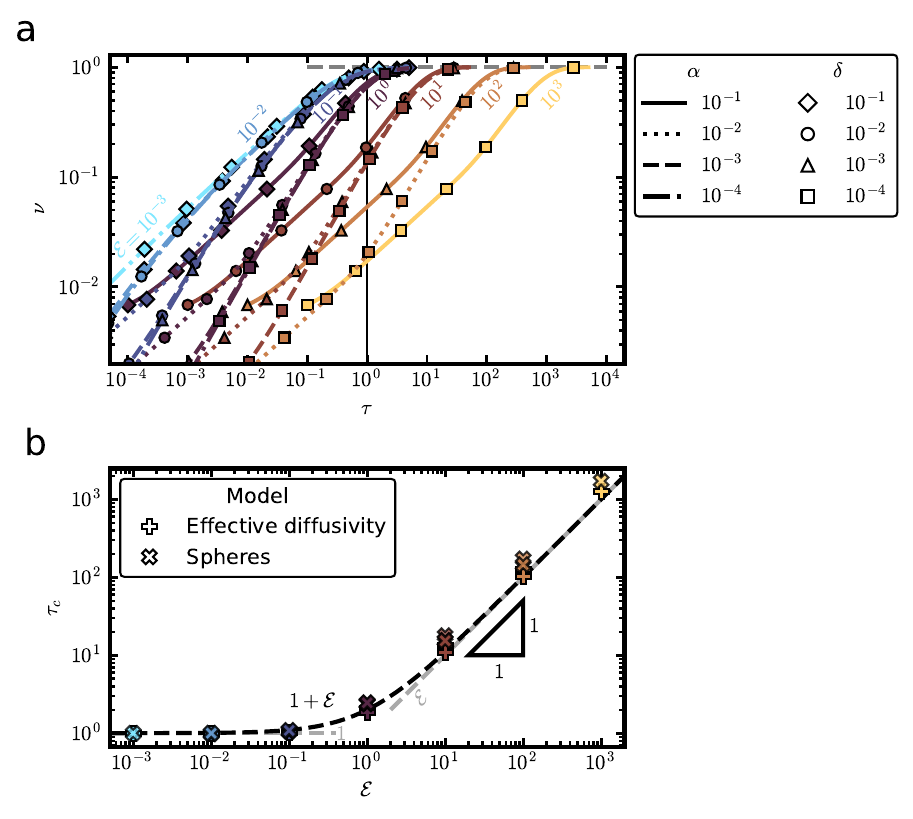}
    \caption{The Encapsulation number $\En=\alpha/\delta$ captures the characteristic timescale of diffusion from a coated droplet: (a) normalized diffused mass of solute, $\nu$, as a function of time. The time required to approach full depletion is $1$ if $\En\ll1$ and is $\En$ if $\En\gg1$. (b) Characteristic diffusion timescale $\tau_\mathrm{c}$ as a function of $\En$. The timescale is obtained from the numerical solution of the model that represents coating hindrance through an effective diffusivity (``$+$'' symbols), and of the model representing a monolayer of spherical particles with interfacial coverage $\phi_0$ (``$\times$'' symbols). The numerical data follow the combination of asymptotes $1+\mathcal{E}$.}
    \label{fig:diffusion-timescale}
\end{figure*}

To test the predictive power of $\En$, we analyze its relationship with the characteristic timescale of mass transfer. We examine the time evolution of the total amount of diffused solute by computing the normalized solute mass $\nu$:
\begin{equation}
    \nu = \frac{\int_R^\infty (C - C_\mathrm{out})4\pi r^2\, dr}{4/3\, \pi R^3(C_\mathrm{in} - \kappa C_\mathrm{out})},
\end{equation}
where the numerator is the mass of solute that has diffused outside the droplet at time $t$, and the denominator is the total mass initially available for diffusion.
Fig.~\ref{fig:diffusion-timescale}a shows the time evolution of $\nu$ for $\alpha$ and $\delta$ each taking values $\{10^{-1}$, $10^{-2}$, $10^{-3}$, $10^{-4}\}$. Two qualitatively different behaviours are found. For $\En \ll 1$, regardless of the separate values of $\alpha$ and $\delta$, $\nu$ reaches steady-state at a dimensionless time $\tau\approx1$ like a bare droplet. Conversely, when $\En \gg 1$, the normalized solute mass approaches steady-state at a dimensionless time of $\tau\approx\En$. Because this timescale is much longer than the one for a bare droplet, we define this as the behavior of a capsule.
To better demonstrate that $\En$ uniquely predicts the characteristic timescale of diffusion, $\tau_\mathrm{c}$, Fig.~\ref{fig:diffusion-timescale}b shows $\tau_\mathrm{c}$ plotted against $\En$  with ``$+$'' symbols. The symbols are colored to match the corresponding curves in Fig.~\ref{fig:diffusion-timescale}a.
The figure shows that the two limits for $\En\ll1$ (horizontal gray line) and $\En\gg1$ (oblique gray line with slope $1$) can be combined into
\begin{equation}\label{eq:tc}
    \tau_\mathrm{c} = 1 + \En,
\end{equation}
which accurately describes $\tau_\mathrm{c}$ for all values of $\En$ (dashed black line). Because $\En$ distinguishes whether mass transfer in a coated droplet more closely resembles that of a bare droplet or that of a capsule, we name it the ``Encapsulation number''. In the Supplementary Material, we show using scaling analysis that Eq.~\eqref{eq:diffusion-effective-diff} reduces to the diffusion equation for a bare droplet when $\En \ll 1$, and to the diffusion equation for a capsule when $\En \gg 1$, consistent with the predictions of the model proposed for release from colloidosomes \cite{Yow2009}. 
The ``$\times$'' symbols in Fig.~\ref{fig:diffusion-timescale}b were obtained by solving the coverage model (Eq.~\eqref{eq:Fick-Jacobs}), which is based on a more detailed description of the particle coating and is in agreement with experimental findings on solute diffusion and droplet evaporation in Pickering emulsions, colloidosomes, and liquid marbles \cite{Overveld2025,Oratis2026}. Our effective diffusivity model shows good agreement with the coverage model, providing an additional validation. Furthermore, because for the coverage model the dimensionless group $\alpha / \sqrt{1-\phi_0}$ determines whether the layer affects diffusion, we can define $\En = \alpha / \sqrt{1-\phi_0}$ as a special case of the Encapsulation number for a layer of spheres.

\subsection{Effect of fluid properties}

\begin{figure*}[t]
    \centering
    \includegraphics[width=15cm]{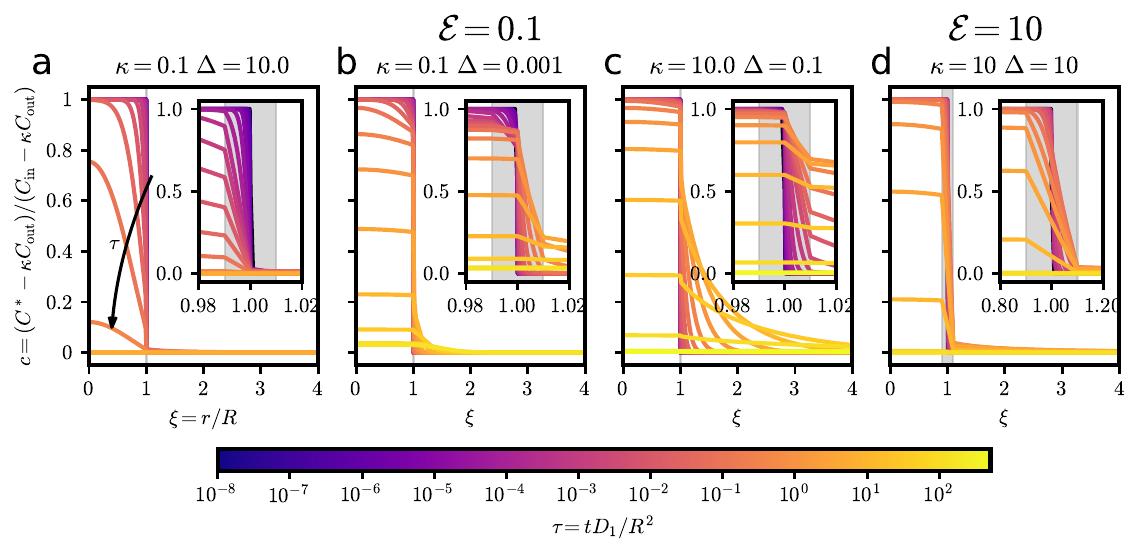}
    \caption{Effect of the partition coefficient $\kappa$ and of the outer-to-inner-liquid diffusivity ratio $\Delta=D_2/D_1$ for two pairs of values of coating-to-droplet size ratio, $\alpha=a/R$, and coating-to-droplet diffusivity ratio, $\delta = D_{\mathrm{c},1}/D_1 = D_{\mathrm{c},2}/D_1$: when $\alpha=0.01$ and $\delta=0.1$ the Encapsulation number is $\En = 0.1 \ll 1$, and the concentration profiles of the coated droplet resemble those of a bare droplet, for which mass transfer is limited by (a) diffusion in the droplet, (b) diffusion in the continuous phase, or (c) solubility; (d) when $\alpha=0.1$ and $\delta=0.01$ the Encapsulation number is $\En = 10 \gg 1$, and mass transfer is limited by diffusion in the coating. Each plot includes an inset showing a close‑up of the droplet interface.}
    \label{fig:concentration-fluid}
\end{figure*}

We have shown that the encapsulation number $\En$, based solely on the coating properties, identifies two distinct regimes of mass transfer in coated droplets for a fictitious solvent pair with identical properties. Because experiments indicate that the properties of the solvents can impact mass transfer from a coated droplet \cite{binks2010selective, Oratis2026}, we now test the predictive power of $\En$ for a general pair of solvents. We therefore analyze the effect of the partition coefficient, $\kappa$, and of the continuous-phase-to-droplet diffusivity ratio, $\Delta$. By running simulations for different combinations of $\alpha$, $\delta$, $\kappa$, and $\Delta$, we identify four qualitatively different regimes, which are shown in Fig.~\ref{fig:concentration-fluid}.

Panels (a-c) show three cases with low Encapsulation number, $\En=0.1$, while panel (d) shows a case for high Encapsulation number, $\En=10$. For the three cases with low Encapsulation number (Fig.~\ref{fig:concentration-fluid}a,b,c), $\kappa$ and $\Delta$ are varied in different combinations of qualitatively different scenarios: (a) high solubility and high diffusivity, (b) high solubility and low diffusivity, (c) low solubility and high diffusivity. For all three cases with $\En=0.1$, the concentration gradient in the coating is smaller than in the fluid, consistent with the expectation that for $\En\ll1$ the behavior approaches that of a bare droplet. In contrast, the concentration gradient for the droplet in Fig.~\ref{fig:concentration-fluid}d, for which $\En\gg1$, lies in the coating.

The differences between the three cases with $\En=0.1$ are not due to the coating and can be understood in terms of the mass transfer limitations in the liquid phases. The droplet in Fig.~\ref{fig:concentration-fluid}a depletes on a timescale of $\tau_\mathrm{c}=1$, because mass transfer is limited by diffusion inside the droplet. The droplets in Fig.~\ref{fig:concentration-fluid}b and c deplete more slowly, limited by diffusion in the continuous phase and by solubility, respectively.  
These regimes correspond to those that can be found for diffusion from a bare droplet \cite{Oratis2026}: when the solubility in the continuous phase is high ($\kappa\ll1$), and the diffusivity is sufficiently low ($\Delta\ll\kappa^2$), the concentration gradient is localized in a diffusion layer that progressively penetrates into the continuous phase, as in Fig.~\ref{fig:concentration-fluid}b. If the solubility in the continuous phase is low ($\kappa\gg1$) and the diffusivity is also sufficiently low ($\Delta\ll\kappa$), mass transfer takes place in a fully developed diffusion layer (Fig.~\ref{fig:concentration-fluid}c)

\begin{figure*}[t]
    \centering
    \includegraphics[width=10cm]{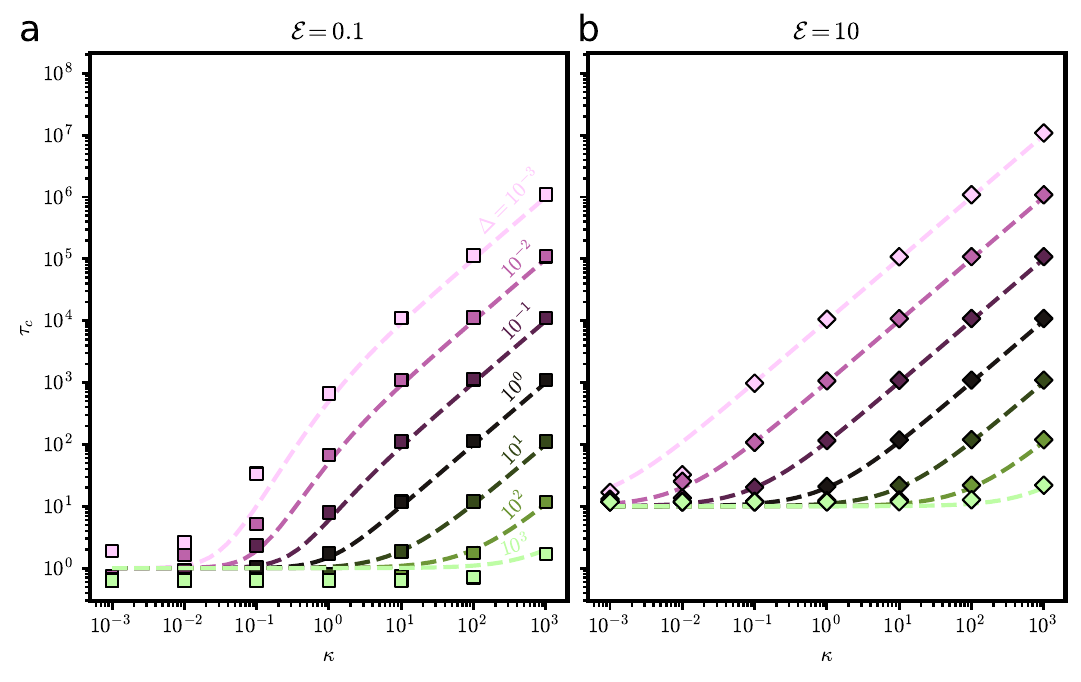}
    \caption{Effect of the outer-to-inner-liquid diffusivity ratio $\Delta$ and of the partition coefficient $\kappa$ on the characteristic mass transfer timescale of a coated droplet, $\tau_\mathrm{c}
    $: (a) when $\En\ll1$, mass transfer is dominated by the fluid and $\tau_\mathrm{c}$ follows the characteristic timescale of a bare droplet (dashed lines); (b) when $\En\gg1$ mass transfer is dominated by the coating, and $\tau_\mathrm{c}$ follows the characteristic timescale of a capsule (dashed lines).}
    \label{fig:fluid-effect}
\end{figure*}

To confirm that the Encapsulation number alone captures the dominant mass transfer mechanism, in Fig.~\ref{fig:fluid-effect} we consider two values of $\En$ in the two different regimes, and vary both $\Delta$ and $\kappa$ over the range $\{10^{-3}, 10^{-2}, 10^{-1}, 10^{0}, 10^{1}, 10^{2}, 10^{3}\}$. Fig.~\ref{fig:fluid-effect}a shows the numerical solutions for the characteristic timescale, $\tau_\mathrm{c}$, for $\alpha=1/100$ and for $\delta=1/10$, which give an Encapsulation number $\En=0.1\ll1$ (squares), and Fig.~\ref{fig:fluid-effect}b shows $\tau_\mathrm{c}$ for $\alpha=1/10$ and $\delta=1/100$, which give an Encapsulation number $\En=10\gg1$ (diamonds). The dashed lines represent the theoretical timescale of mass transfer for a bare droplet (Fig.~\ref{fig:fluid-effect}a) and for a capsule (Fig.~\ref{fig:fluid-effect}b), which have been derived in the Supplementary Information. As can be seen, the numerical timescale matches the theoretical prediction, and when $\En\ll1$ diffusion occurs similarly to a bare droplet, while when $\En\gg1$ diffusion occurs similarly to a capsule. The deviation of $\tau_\mathrm{c}$ from the theoretical limit at low values of $\Delta$ and $\kappa$ (very high solubility and very low diffusivity) indicates that in this regime, even for $\En\gg1$, the coating can affect diffusion. These coating-limited regimes, inaccessible in practice because of the extreme values of partition coefficient and diffusivity, are derived theoretically and further detailed in the Supplementary Information. We can conclude that the Encapsulation number predicts whether interfacial diffusion in a coated droplet is dominated by the coating or by the fluid.

\section{Conclusions}

We hypothesized that a unified diffusion model should be able to predict the different outcomes of mass transfer in a Pickering droplet, from encapsulation to unhindered diffusion. We developed a model that is sufficiently general to be applicable to a variety of different systems found in applications, and sufficiently detailed to capture the concentration gradients that govern diffusion in such multiphase systems.

By solving the model equations, we showed that diffusion can be limited either by the fluid or by the coating, giving rise to two distinct regimes determined by the coating-to-droplet size ratio and the coating-to-droplet diffusivity ratio. The single combination of these two parameters gives a dimensionless group, which we named Encapsulation number, $\En$, that discriminates between two distinct regimes of mass transfer. 
When the Encapsulation number is much larger than $1$, diffusion through the coating is the slowest process; thus it dominates mass transfer, which takes place as in a capsule, similarly to what was proposed for colloidosomes \cite{Yow2009}. On the other hand, when the Encapsulation number is much smaller than $1$, diffusion in the fluid dictates mass transfer, which will then be similar to that in an uncoated droplet. We also extended the interfacial coverage model, previously applied to diffusion from droplets coated with spherical particles, to a spherical geometry.

To enable direct comparison with experiments, we analyzed the impact of the different diffusivity and partitioning of the solute in each of the two fluids. When the Encapsulation number is smaller than $1$, the mass transfer resistance is located in the coating, while when $\En\ll1$ the mass transfer resistance is located in the fluid. In the latter case, according to the value of the partition coefficient and of the diffusivity ratio, mass transfer can be limited by diffusion inside the droplet, by diffusion in the continuous phase, or by solubility at the fluid-fluid interface, similarly to a bare droplet \cite{Oratis2026}. If the solubility in the outer phase is high and the diffusivity is low, the coating can limit mass transport even if $\En\gg1$. However, this requires extreme values that might not be achievable in practice.

The timescale predicted by our model is consistent with the timescale reported in experiments of diffusion from a single droplet \cite{Liu2024, Oratis2026}, or from a particle-coated alginate film \cite{rosenberg2011diffusion}, as summarized in Table~\ref{tab:tc-single-drop}. For diffusion from bulk emulsions, a similar comparison cannot be made because the rate of mass transport is limited by other mechanisms, such as mass transfer of solute from the continuous phase to air \cite{miyazaki2017drying}. Encapsulation studies typically report that a very high surface coverage is needed to reduce the release rates from that of uncoated droplets \cite{binks2010selective, Jia2023, Yow2009, Thompson2010, Kim2007}. Our framework explains this observation in terms of the Encapsulation number, which, assuming hexagonal close packing of the particles at the interface, is smaller than $1$ for all cases (Tab.~\ref{tab:En-encapsulation}). By pre-shrinking the droplets \cite{binks2010selective}, swelling \cite{Jia2023} or sintering \cite{Yow2009} the particles, buckling the layer \cite{Kim2007}, or covering it with a polymer \cite{Thompson2010}, the coating diffusivity decreases, and its thickness increases so that it dominates diffusion and $\En$ is lower than $1$. This work gives a tool to aid in the study and design of particle-coated droplets, and, compared to existing models, is sufficiently general to be applicable to the design of macroscopic systems, and sufficiently accurate to give a correct representation of the concentration gradients. Thanks to its generality, by tailoring the effective diffusivity coefficient, it can be applied to the most diverse systems.

\begin{table}
    \centering
    \caption{Comparison between the characteristic timescale predicted by our theory and measured experimentally for diffusion from a single Pickering droplet. Since all three cases use spherical particles, we evaluate the Encapsulation number, $\En$, as $\delta=\sqrt{1-\phi_0}$, with $\phi_0=0.9$ (ordered close packing of spheres). The reported timescale is taken as one-half of the maximum measurement time.}
    \begin{tabular}{ccccccc}
        Source & $a$ [$\mathrm{\mu m}$] & $R$ [$\mathrm{\mu m}$] & $D_1$ [$\mathrm{m^2/s}$] & $\En$ & $t_c$ (reported) & $t_c$ (estimated) \\
        \hline
        \cite{rosenberg2011diffusion} & $1$ & $1\times10^3$ & $1\times10^{-10}$ & $7\times10^{-3}$ & $2.5\ \mathrm{h}$ & $3\ \mathrm{h}$ \\
        \cite{Liu2024} & $0.1$ & $250$ & $4.2\times10^{-10}$ & $1\times10^{-3}$ & $100\ \mathrm{s}$ & $149\ \mathrm{s}$ \\
        \cite{Oratis2026} & $2$ & $600$ & $4.2\times10^{-10}$ & $1\times10^{-2}$ & $18\ \mathrm{min}$ & $14\ \mathrm{min}$ \\
        \hline
    \end{tabular}
    \label{tab:tc-single-drop}
\end{table}

\begin{table}
    \centering
    \caption{Values of $\En$ in various encapsulation studies, assuming ordered close packing of the spherical particles at the interface.}
    \begin{tabular}{cccc}
        Source & $a$ [$\mathrm{\mu m}$] & $R$ [$\mathrm{\mu m}$] & $\En$ \\
        \hline
        \cite{binks2010selective} & $0.5$ & $8$ & $0.2$ \\
        \cite{Jia2023} & $0.1$ & $3$ & $0.1$ \\
        \cite{Yow2009} & $0.18$ & $3.8$ & $0.15$ \\
        \cite{Kim2007} & $40$ & $1$ & $8\times10^{-2}$ \\
        \cite{Thompson2010} & $1.2$ & $100$ & $0.037$ \\
        \hline
    \end{tabular}
    \label{tab:En-encapsulation}
\end{table}

For coating geometries and properties beyond those of spherical particles, or when the solvent molecules are comparable in size to the particles \cite{rosenberg2011diffusion}, the effective diffusion coefficient can be determined through more detailed simulations \cite{magda1985molecular} and subsequently used in this continuum model. Furthermore, the Encapsulation number identifies whether mass transfer is dominated by diffusion in the fluid or in the coating. When the fluid dominates, the hindrance of the coating is negligible; thus these kinds of droplets are suitable for applications requiring fast mass transfer between the two phases, for example, chemical reactions. We showed that in this regime mass transport is largely affected by the properties of the two phases, and a correct selection of solvents can further enhance reaction rates. On the other hand, when the coating dominates, the droplets become capsules and are suitable for encapsulation and controlled release. For these applications, prior research has mostly focused on controlling the coating morphology, and thus its effective diffusivity, to achieve the desired release. Our results suggest a possible avenue for controlling the release rate by tuning the thickness of the coating.

\section*{Acknowledgments}
We thank T.E. Burdyny, A.G. Marín, and B.P. Binks for helpful discussions.
This work is supported by the Dutch Research Council (NWO) under Grant Number 19929 (Grant ID: 10.61686/CCWYA78409).

\section*{CRediT authorship contribution statement}
M. C.: Methodology, Investigation, Software, Formal analysis, Writing - Original Draft. T. J. J. M. v. O.: Methodology, Software, Formal analysis, Writing - Review \& Editing. A. T. O.: Methodology, Formal analysis, Writing - Review \& Editing. V. G.: Conceptualization, Supervision, Writing - Review \& Editing.

\section*{Data availability}
Data and code supporting this publication are openly available \cite{DataAndCode}.

\bibliography{references.bib}

\end{document}